\pdfoutput=1
\documentclass[conference]{IEEEtran}
\IEEEoverridecommandlockouts
\usepackage{cite}
\usepackage{amsmath,amssymb,amsfonts}
\usepackage{algorithmic}
\usepackage{graphicx}
\usepackage{textcomp}
\usepackage{xcolor}
\usepackage{enumitem}
\usepackage{booktabs}
\usepackage{array}
\usepackage{makecell}
\usepackage{multirow}
\usepackage{threeparttable}
\usepackage{colortbl}
\usepackage{utfsym}
\usepackage{siunitx}
\usepackage[colorlinks=true,linkcolor=black,citecolor=black,urlcolor=blue]{hyperref}

\colorlet{ourrow}{gray!10}
\newcommand{\best}[1]{\textbf{#1\%}}
\newcolumntype{G}{p{3pt}p{3pt}}

\usepackage[letterpaper, textwidth=184mm, textheight=239mm, left=17mm, vcentering]{geometry}
\def\BibTeX{{\rm B\kern-.05em{\sc i\kern-.025em b}\kern-.08em
    T\kern-.1667em\lower.7ex\hbox{E}\kern-.125emX}}
\begin{document}

\title{From Coverage to Checking: A Post-Training Recipe for SystemVerilog Testbench Stimulus and Checking}

\author{\IEEEauthorblockN{Cristian Gutierrez-Gomez\textsuperscript{1,*}, Arnau Ayguade\textsuperscript{1}, Bernat Homs\textsuperscript{2,3}, Emanuele Parisi\textsuperscript{2},\\
Razine Moundir Ghorab\textsuperscript{2}, Gokcen Kestor\textsuperscript{2}, Miquel Moreto\textsuperscript{2,3} and Dario Garcia-Gasulla\textsuperscript{1}\vspace{1.2ex}}
\IEEEauthorblockA{\textsuperscript{1}Artificial Intelligence Institute, Barcelona Supercomputing Center (BSC), Barcelona, Spain\\
\textsuperscript{2}Computer Science Department, Barcelona Supercomputing Center (BSC), Barcelona, Spain\\
\textsuperscript{3}Universitat Polit\`ecnica de Catalunya (UPC), Barcelona, Spain\\[1.2ex]
\textsuperscript{*}Corresponding author: cristian.gutierrez@bsc.es}}

\maketitle

\begin{abstract}
Design verification is a central component of hardware development. Current challenges involve creating sufficient tests and design coverage closure. Existing post-training methods for LLM-based design verification have posed testbench generation primarily as a stimulus-generation task optimizing for coverage, leaving functional checking largely unexplored. While stimulus generation can be supervised using a golden design and a coverage signal, functional checking additionally requires a diverse population of faulty design variants to learn to distinguish correct from incorrect behavior. This sets an additional scaling challenge for post-training methods, as each testbench must be evaluated against multiple variants in order to provide a rich-enough supervision signal. To explore the benefits of following this more ambitious approach, we programmatically generate hidden populations of netlist-level mutations that provide this supervision. Building on this, we introduce CheckmateRTL, an end-to-end post-training recipe for SystemVerilog testbench stimulus-generation and functional checking. Our approach combines teacher distillation with reinforcement learning from verifiable rewards (RLVR) across syntax, stimulus and checking objectives through six verifiable rewards. We apply this recipe to 9B and 27B parameter models and evaluate on CVDP's non-agentic tasks, where results show a 27B model can surpass frontier models GLM-5.2-FP8 (753B) and Kimi-K2.5 (1T). Despite training in a non-agentic setting, our approach also transfers to the CVDP Heavy Agentic evaluation. The most notable gain is present in functional checking, where our 27B model reaches 36.2\% pass@1 on non-agentic CVDP cid013, 12.8\% points ahead of the rest of frontier and RTL--specialized models. Our pipeline runs entirely on open-source tooling. As part of this work, we port existing design verification benchmarks from commercial EDA tools to open-source alternatives, lowering the barrier for future research. The open-source benchmark ports, datasets, and trained models are released openly with this work.
\end{abstract}

\begin{IEEEkeywords}
LLM-based design verification, testbench generation, off-policy distillation, reinforcement learning from verifiable rewards, stimulus generation, coverage, functional checking.
\end{IEEEkeywords}

\section{Introduction}

%-- Motivate Design Verification
% Importance of dv
% The choice we did of SystemVerilog

Design verification sits right at the core of all stages of hardware development, from ideation to manufacturing. 
With industry demand for verification engineers growing, design engineers are often involved in verification too.
The 2026 Siemens EDA \& Wilson Research Group Functional Verification Study~\cite{siemens_wilson_2026_functional_verification} estimated that verification consumes 49\% of IC/ASIC projects' efforts, identifying as primary challenges the creation of sufficient testbenches and the design coverage closure. SystemVerilog remains foundational to RTL verification, replacing legacy Verilog and co-living with other software-oriented languages.

%-- Gap in AI/ML design verification 
% Most work falls on rtl-generation
% Dv work falls on stimulus
% stimulus alone is insufficient 
% (no-op) tesbenches concept

Large Language Models (LLMs) have seen increasing adoption in hardware design tasks, particularly in Register-Transfer Level (RTL), framed for the most part as a code-generation problem~\cite{wei2025vericoder,wang2025insights,zhu2026qimeng,chen2026chipseek,deng2026ace}. The smaller body of work focusing on design verification has predominantly treated Verilog/SystemVerilog testbench generation as a stimulus problem~\cite{zhang2025llm4dv,zhang2026llmcov,nadimi2025tb,zhang2026chorus}, optimizing for code coverage without actively enforcing functional checks. Coverage alone does not imply meaningful verification; a testbench could be exercising a design extensively without checking a single output, accepting both correct and faulty implementations. While the field has begun addressing this by applying mutation-aware post-training to test-plan generation~\cite{kochar2026grpo}, implementation remains relegated to a separate, substantially larger model. We propose a single fully capable model to handle the entire pipeline end-to-end, unifying test-plan generation with testbench generation.

\begin{figure}[t!]
  \centering
  \includegraphics[width=\linewidth]{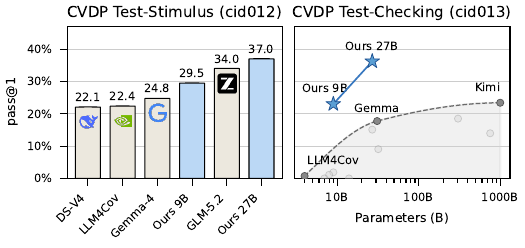}
  \caption{Pass@1 results of our 9B and 27B models on CVDP non-agentic testbench stimulus and checking tasks.}
  \label{fig:main}
\end{figure}

%-- Checking
% State why training for checking is harder than for stimulus (you need an additional buggy DUT)
% Justify that commercial tools limited seats and air-gapped constraint cannot scale with RL

While stimulus generation requires a testbench and a golden Device Under Test (DUT) to provide a code coverage signal, training for functional checking additionally requires faulty DUT variants that the testbench must discriminate from the golden implementation. Though, a single faulty variant provides narrow supervision; robust checking therefore requires a large and diverse population of bugs. Generating syntactically valid but functionally incorrect variants using LLMs requires complex generation and validation pipelines~\cite{jasper2025buggen} introducing significant overhead. In contrast, we use Yosys~\cite{Yosys} to programmatically inject netlist-level mutations into each golden DUT. This expanded variant population provides a richer supervision to scale training for functional checking, but also multiplies the required number of simulations. At such scale, commercial EDA tools become a limitation because of licensing costs, limited concurrent seats, and air-gapped environments. We therefore rely exclusively on open-source tooling throughout our work.

%-- Our solution
% Headline Results
% Contributions

To address these challenges we introduce \textbf{CheckmateRTL}, an end-to-end post-training recipe for SystemVerilog testbench stimulus-generation and functional checking. We combine off-policy distillation with reinforcement learning (RLVR), using six rewards across \textit{Syntax}, \textit{Stimulus}, and \textit{Checking} objectives, and train 9B and 27B parameter models. We evaluate our approach against six frontier open-weight models and five RTL--specialized models. Our 27B model consistently achieves the highest pass-rates across all evaluated stimulus-generation and functional-checking benchmarks: 84.7\% on AutoEval-ECov~\cite{zhang2026llmcov}, 37.0\% on CVDP stimulus-generation (cid012), and 36.2\% on CVDP functional checking (cid013). Despite being trained exclusively in a non-agentic setting, our approach also transfers to CVDP Heavy Agentic. With this work, we release the open-source benchmark ports, together with datasets and trained models\footnote{\url{https://huggingface.co/collections/AI-Institute-BSC/checkmatertl}}.

\section{Background and Related Work}

% For RTL benchmarks i've chosen as timeline: VeriGen as the first code-completion (copilot style) as the one who started it all. Then the classic ones: VerilogEval & RTLLM which introduced Spec-to-RTL and the use of simulators and proper tests. This is then expanded to other DSLs (PyVHDL) and down the pipe to the phyical level Syn & PPA (Pluto, Turtle). 
% Then I introduce CVDP, and I link with design verification benches: LLM4DV as the initial one and then AutoEval-ECov and CVDP-ECov as adaptations. (maybe worth mentioning TBnTB adapts cid012 by swapping to RivieraPro and adding to code-coverage, branch and functional covs.
% Towards the end we could make special emphasis on how NO verif bench uses OSS tools... Linking with the comment that Verilator supports (Property, Covergroup, FSM, Line and Toggle; maybe point a footnote to https://verilator.org/guide/latest/simulating.html#coverage-analysis); FSM being the youngest which landed in April 2026

Early RTL benchmarks focused on single-module code-completion tasks~\cite{thakur2024verigen}, later progressing to more complex specification-to-RTL generation with simulator-based functional evaluation~\cite{lu2024rtllm, pinckney2025revisiting}. This approach has since been expanded to other hardware description languages~\cite{10.1145/3670474.3685948} and down to the physical level with synthesis and physical metrics \cite{abdelatty2025pluto,garcia2025turtle,albertibinimelis2026revisiting}. Recently, CVDP~\cite{pinckney2025comprehensive} introduced 783 expert-authored problems across code generation, code comprehension, and design verification, the latter including testbench stimulus and checking, assertion generation, and debugging tasks. Also in design verification, AutoEval-ECov and CVDP-ECov~\cite{zhang2026llmcov} reformulate VerilogEval and CVDP cid012, respectively, as testbench stimulus generation benchmarks. Motivated by existing agentic coding benchmarks~\cite{jimenez2023swebench}, CVDP introduced heavy-agentic tasks over real-world RTL repositories.

% For models I've decided to split it onto: (1) RTL general models (2) RTL general models that leverage TB generation in its pipeline (3) RTL models targetting specifically design-verification.
% With a special emphasis on those who used post-training (DPO, RL)
% We could also exploit the difference between the first models we are listing (VeriCoder, TBnTB, VeriThoughts, VeriPrefer, CodeV-R1) are pre-agentic revolution... New ones like (IndustrialCoder, ACE-RTL, LLM4Cov) are already thought out for agentic...
% Here we *must* give special attention to the fact that NO-ONE has reported checking

Training methods for RTL generation initially relied on supervised learning over Verilog data, filtered for functional correctness~\cite{wei2025vericoder}. However, the scarcity of supervised samples motivated the use of synthetic data generation pipelines~\cite{yubeaton2026verithoughts} to refine filtering and retain higher-quality samples. These functional signals were later incorporated~\cite{wang2025insights} in initial post-training methods through Direct Preference Optimization (DPO), with TBnTB~\cite{nadimi2025tb} using coverage as the preference criteria for stimuli generation. 
Following on the success of Reinforcement Learning from Verifiable Rewards (RLVR)~\cite{guo2025deepseek}, RTL post-training moved towards on-policy settings where the model is constantly generating rollouts that are then scored and used to update the model in-place. Such approaches started by leveraging equivalence checking as the reward~\cite{zhu2026qimeng}, later work expanding it to cover syntax, functionality, synthesis and PPA~\cite{chen2026chipseek}. 
For coverage-driven stimulus generation, LLM4Cov~\cite{zhang2026llmcov} acknowledge the limitation of running simulation on-policy and adopt an offline curriculum learning approach. Beyond coverage, GRPO-Smu~\cite{kochar2026grpo} incorporates mutation-based rewards into test-plan generation, delegating testbench generation to a separate, larger model. Our work instead covers both planning and implementation within a single model.

% Agentic systems: what I want to express is that custom feedback agentic systems are capable of solving virtually anything you throw at them; however, our research question is built upon Yubeaton et al, where they explore the agentic frontier of general coding(terminal)-harnesses like ClaudeCode and Codex. We follow this exact work by using OpenCode and no iterative feedback loop.
% As for the timeline we can split in (1) pre-tool-calling: verilogcoder, mage 2024 (2) llms get capable at tool-calling: ace-rtl, horizon, and, (3) general coding harnesses 2026-present

Agentic approaches in RTL were first explored while structured tool-calling was just at its infancy~\cite{teknium2025hermes}. Early work relied on, often complex, multi-agent pipelines covering planning, generation, verification and repair~\cite{ho2025verilogcoder}. As tool-calling and model capabilities improved, later systems scaled test-time compute through increasingly autonomous, yet still custom, feedback loops~\cite{deng2026ace,yu2026agentic} and self-improving architectures~\cite{agentrys2026cvdp}, reporting substantial gains on CVDP. In parallel, Yubeaton et~al.~\cite{yubeaton2026exploring} provide a systematic evaluation on the CVDP agentic subset, using a model-agnostic general coding harness with no evaluator feedback whatsoever. We follow this line of work, using OpenCode~\cite{opencode2026} as a general coding harness, with no custom outer iteration nor feedback loop.

\section{Methodology}

\subsection{Data Collection and Curation}

We begin by collecting 877,051 SystemVerilog snippets from TheStack V1 and V2~\cite{kocetkov2023the}, MetRex\cite{abdelatty2025metrex} and our own GitHub crawl of 4,445 projects released under an Apache-2 or MIT license. For each snippet we extract the top-module and the port list interface using Yosys~\cite{Yosys}. Each snippet is compiled against Icarus Verilog~\cite{williams2002icarus} using the \texttt{-g2012} flag\footnote{Icarus Verilog \texttt{-g2012} flag enables the IEEE1800-2012 standard, which includes SystemVerilog.}. We discard snippets that fail to compile or exceed our training context budget of 16,384 tokens. This leaves us with a dataset of 84,588 self-contained, compilable and testable SystemVerilog snippets that can be used as DUT for a potential testbench generation task. 

\subsection{Data Generation}

Our data generation pipeline turns the collected SystemVerilog snippets into training datasets. In (1), we use a teacher model to produce test-plans and testbenches, retaining only examples whose testbench compiles and passes on the DUT. In (2), problems for which the teacher fails to produce a valid testbench are reused as harder stimulus-generation tasks for RL.
We also sample successful testbenches, remove the checking logic, and pose them as RL checking tasks. Finally, (3) and (4) cover mutation generation and decontamination, respectively.

\begin{figure}[h]
  \centering
  \includegraphics[width=0.7\linewidth]{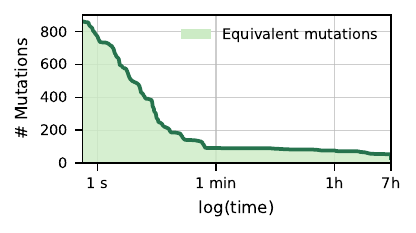}
  \caption{Formal equivalence checking using 112 workers on 860 pairs of golden DUT and mutation. All 860 mutations are initially unclassified. At the end, 32 are equivalent, 23 time out after two hours of individual solver runtime, and 31 result in error. In total, 774 of 860 (90\%) are ruled-out as non-equivalent.}
  \label{fig:mutations}
\end{figure}

To scale our method, two key assumptions are made. First, if a generated testbench $\mathcal{T}$ compiles and passes on the DUT, we assume its accompanying test-plan $\mathcal{P}$ is correct and accept the triplet $(\mathrm{DUT}, \mathcal{P}, \mathcal{T})$ as a valid supervised training example. Second, we assume all generated mutations are formally non-equivalent to the reference DUT and should therefore be rejected by a correct testbench. Formally checking every mutation would require up to 236,880 equivalence checks, which is computationally prohibitive. We validate this assumption empirically at a smaller scale in Figure~\ref{fig:mutations}.

\textbf{(1) Supervised data generation:} \label{sec:supervised-generation} We use Gemma-4-31B \cite{team2026gemma} to generate training data at scale with vLLM~\cite{kwon2023efficient}. Given a DUT, we prompt Gemma to generate a structured natural-language test-plan $\mathcal{P}$, we use this to condition on both the DUT and $\mathcal{P}$ to generate a testbench $\mathcal{T}$. We discard traces where $\mathcal{T}$ fails to compile or pass on the reference DUT. This gives us 43,974 triplets $(\text{DUT}, \mathcal{P}, \mathcal{T})$. For each triplet we sample two directions: test-plan generation, $\text{DUT} \to \mathcal{P}$; and testbench generation, $(\text{DUT},\, \mathcal{P}) \to \mathcal{T}$. Resulting in a total of 87,948 supervised training examples.

\textbf{(2) Reinforcement-learning task construction:} For reinforcement learning we build a dataset of 12,179 samples targeting two tasks: Testbench Stimulus and Testbench Checking. For the former, 7,573 stimulus exemplars where the teacher model, Gemma-4-31B~\cite{team2026gemma}, failed to produce a valid passing testbench. For the latter, 4,606 checking exemplars sampled from our supervised dataset after prompting the teacher model to strip all checking logic for re-implementation.

\textbf{(3) Mutation generation:} To provide a functional-checking signal, we generate up to 20 gate-level netlist mutants per DUT using \texttt{yosys mutate}~\cite{Yosys}. Under our scaling assumption, each mutant is treated as faulty, thereby, a candidate testbench  must pass on the reference DUT and reject as many mutants as possible. All through training, mutants are kept hidden from the model.

\textbf{(4) Decontamination:} CVDP non-agentic problems were authored from scratch~\cite{pinckney2025comprehensive}, and their reference solutions are not publicly available. By contrast, because CVDP Heavy Agentic is derived from public RTL repositories, we remove training examples whose DUT matches any agent-visible source file. We filter raw comment and whitespace normalized exact matches, and DUTs for which at least 80\% of their token 10-grams occur in a source file. This leaves us with 84,246 supervised and 11,844 reinforcement learning examples, respectively.

\subsection{Off--Policy Distillation (OfPD)} \label{off-policy-distill} 

We start from the Qwen3.5-9B and Qwen3.6-27B~\cite{yang2025qwen3} instruct checkpoints and apply supervised fine-tuning (SFT) on 84,246 successful teacher traces, reasoning included, learning $\theta$ parameters for (a) test-plan generation, $f_{\theta}(\text{DUT}) \to \mathcal{P}$; and (b) testbench generation conditioned by a test plan, $f_{\theta}(\text{DUT},\, \mathcal{P}) \to \mathcal{T}$. 
Our goal with this initial learning stage is two-fold. First, we believe this multi-task setting mirrors best the workflow of design verification engineers, allowing our model to reason at a high level about functional intent, edge cases, requirements and constraints before proceeding with the implementation. Second, to avoid the infamous RL cold-start problem~\cite{guo2025deepseek} where our model fails to generate a diverse-enough set of rollouts causing reward variance within each group to collapse.
Additionally, adopting Gemma's~\cite{team2026gemma} concise reasoning improves training stability by reducing rollout tail-latency.

Training runs for two epochs on 16 NVIDIA H100 GPUs with a global batch size of 128, and 32 H100 with a global batch size of 64, respectively for the 9B and 27B models. Learning rate is set to \num{2e-5} with cosine scheduler and AdamW optimizer. We use Packing to decrease training steps.

\subsection{Reinforcement Learning with Verifiable Rewards (RLVR)} \label{sec:rlvr}  

We apply DAPO~\cite{yu2026dapo} to 11,844 problems  using HuggingFace TRL~\cite{von_Werra_TRL_Transformers_Reinforcement_2020} experimental asynchronous trainer for disaggregated rollout generation. For each problem, the policy samples eight trajectories $\tau_i \sim \pi_{\theta}$, candidate testbenches, which are independently scored against the DUT and a set of mutations to produce a scalar reward $r(\tau_i)$. 

Training runs for a single pass over the RL dataset, using global batch sizes of 60 and 48 and learning rates of \num{7e-6} and \num{6.5e-6} for the 9B and 27B models, respectively. Learning rate is kept constant before applying a cosine decay over the last 40 steps to mitigate entropy collapse.

\begin{figure*}[ht]
  \centering
  \includegraphics[width=0.90\linewidth]{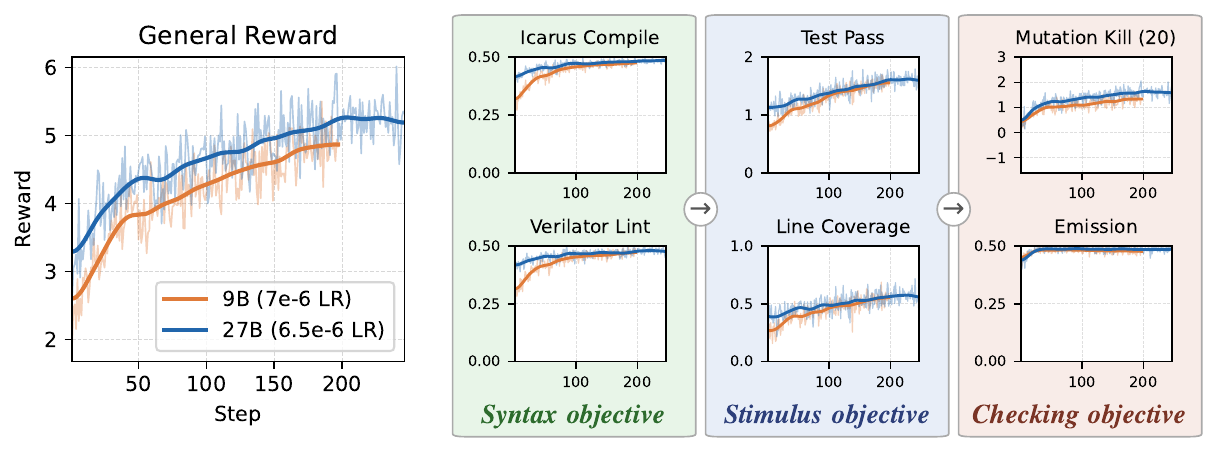}
  \caption{Evolution of the six verifiable rewards through our RLVR~\cite{guo2025deepseek,lambert2024tulu} training phase (\ref{sec:rlvr}) grouped into three objectives: \textit{Syntax}, \textit{Stimulus}, and \textit{Checking}. Arrows indicate logical progression of each objective and reward gating: a testbench must compile before it can be evaluated for stimulus, and must pass on the golden DUT before it can be evaluated for checking.}
  \label{fig:rewards}
\end{figure*}

\subsection{Reward Design and Objectives}

We model the reward as a sum of six verifiable signals, shown in Figure \ref{fig:rewards}, with three logically ordered objectives of increasing complexity: \textit{Syntax}, \textit{Stimulus} and \textit{Checking}. Together, these objectives favour testbenches that compile, simulate successfully the golden DUT, exercise the design extensively, and discriminate between reference and faulty variants.

\textbf{Syntax objective:} We define two complementary binary signals, each scaled to $\{0, 0.5\}$, one for each simulator. The \textit{Icarus Verilog compile} reward performs a compilation of DUT and testbench using the \texttt{-g2012} flag, while the \textit{Verilator lint} reward performs a static check, substantially cheaper than an extra compilation. 

\textbf{Stimulus objective:} Next, we guide the policy towards testbenches that successfully simulate the golden DUT and achieve a high coverage. To do so we define two rewards. The \textit{Test Pass} reward simulates each candidate using both Icarus and Verilator, with each contributing a binary score depending on the outcome of the testbench. Instead of averaging its binary scores, we sum them to obtain a score in the $[0,2]$ range, giving successful simulation a greater weight within the policy. To complement this, the \textit{Line Coverage} reward provides a continuous score in $[0,1]$, computed as the fraction of DUT lines exercised at least once during Verilator simulation. Candidates for which coverage cannot be computed receive a zero reward. % Ensuring the reference DUT passes the candidate testbench, and when doing so, with a high coverage. 

\textbf{Checking objective:} Passing on the golden DUT and achieving high coverage does not guarantee a meaningful verification. In fact, a candidate testbench could satisfy both previous objectives without ever needing to check a single output once and still be rewarded for it. We call such candidates \textbf{``no-op'' testbenches}. To provide explicit supervision for functional checking we introduce the \textit{Mutation kill} reward \eqref{eq:mutationkill}. Each golden DUT comes with a hidden population of up to 20 mutations, namely, $\mathcal{M}^{(i)}$. We simulate the candidate testbench against the golden DUT, for which it has to pass, and against all its mutations. Among mutants that compile, each failed simulation contributes $+0.15$, each whose simulation succeeds contributes $-0.08$. Hence, it can be modeled as:
\begin{equation} \label{eq:mutationkill}
    r^{(i)}_{\mathrm{mutation}}=0.15 \cdot \left|\mathcal{M}^{(i)}_{\mathrm{killed}}\right| - 0.08 \cdot \left|\mathcal{M}^{(i)}_{\mathrm{survived}}\right|\;.
\end{equation}

We deliberately choose asymmetric coefficients to reward mutation kills and penalize surviving mutations. With 20 mutations, a candidate testbench whose mutations all survive receives a negative mutation reward of $-1.6$, whereas a candidate that passes the golden DUT and rejects all mutations receives $+3.0$. In Table~\ref{table:checking-reward-ablation} we show how the addition of the \textit{Checking} objective improves our 9B model performance on cid013 from 0.4\% to 23.0\% without degrading stimulus performance, suggesting that test pass and coverage alone are insufficient to target functional checking, but both \textit{Stimulus} and \textit{Checking} objectives can co-exist within the same policy. We complement this signal with the \textit{Emission} reward, a dense string-matching reward, scaled to $[0, 0.5]$, to ensure the presence of \texttt{\$finish} and \texttt{\$fatal} or \texttt{\$error} checking signals, discouraging never-ending or unchecked testbenches.

\begin{table}[t]
\centering
\caption{Non-agentic CVDP pass@1 with n=5 across training stages.}
\setlength{\tabcolsep}{4pt}
\resizebox{0.65\columnwidth}{!}{%
\begin{tabular}{@{}l cc@{}}
  \toprule
  Model & \makecell{Stimulus\\[-1pt]cid012} & \makecell{Checking\\[-1pt]cid013} \\
  \midrule
  Qwen3.5-9B$\qquad$ & \phantom{0}3.0\% & \phantom{0}1.9\% \\
  + OfPD (SFT) & 11.6\%           & \phantom{0}6.0\% \\
  + RLVR     & 29.5\%           & 23.0\% \\
  \midrule
  Qwen3.6-27B & 19.4\% & 15.1\% \\
  + OfPD (SFT) & 26.6\% & 19.6\% \\
  + RLVR      & 37.0\% & 36.2\% \\
  \bottomrule
\end{tabular}}
\label{table:training-stages-results}
\end{table}

\begin{table}[t]
\centering
\caption{Ablation of checking rewards for our 9B model.}
\setlength{\tabcolsep}{4pt}
\resizebox{0.75\columnwidth}{!}{%
\begin{tabular}{@{}l cc@{}}
  \toprule
  Model
    & \makecell{Stimulus\\[-1pt]cid012}
    & \makecell{Checking\\[-1pt]cid013} \\
  \midrule
  RLVR w/o checking rewards
    & 28.1\%
    & \phantom{0}0.4\% \\
  RLVR (20 mutations)
    & 29.5\%
    & 23.0\% \\
  \bottomrule
\end{tabular}}
\label{table:checking-reward-ablation}
\end{table}

\begin{table*}[t]
\centering
\caption{Evaluation results on AutoEval-ECov, CVDP Non-Agentic and CVDP Heavy Agentic design verification tasks. Best in bold. All models evaluated with vLLM reporting Pass@1 metric over 5 samples. All Heavy Agentic problems are categorized as ``hard''.}
\label{table:design-verification}
\setlength{\tabcolsep}{2pt}
\begin{threeparttable}
\resizebox{\linewidth}{!}{%
\begin{tabular}{@{}l >{\hspace{2pt}}c @{\hspace{2pt}} G @{\hspace{0pt}} cccc @{\hspace{0pt}} G @{\hspace{0pt}} cccc@{}}
\toprule
  &
    & \multicolumn{2}{c}{}
    & \multicolumn{4}{c}{CVDP Non-Agentic}
    & \multicolumn{2}{c}{}
    & \multicolumn{4}{c}{CVDP Heavy Agentic} \\
  \cmidrule{5-8}\cmidrule{11-14}
  Model
    & \makecell{AutoEval\\[-1pt]ECov\tnote{\textdagger}}
    & \multicolumn{2}{c}{}
    & \makecell{Stimulus\\[-1pt]cid012\tnote{\textdagger}}
    & \makecell{Checking\\[-1pt]cid013\tnote{\textdagger}}
    & \makecell{Assertion\\[-1pt]cid014\tnote{\textdagger*}}
    & \makecell{Debug\;\,\\[-1pt]cid016\tnote{\phantom{*}}}
    & &
    & \makecell{Stimulus\\[-1pt]cid012\tnote{\textdagger}}
    & \makecell{Checking\\[-1pt]cid013\tnote{\textdagger}}
    & \makecell{Assertion\\[-1pt]cid014\tnote{\textdagger*}}
    & \makecell{Debug\;\,\\[-1pt]cid016\tnote{\phantom{*}}} \\
  \midrule
  Kimi-K2.5 (1000B)       & 37.1\% & & & 22.1\% & 23.4\% & 36.1\% & 64.6\% & & & 37.5\% & 40.0\% & 37.1\% & 54.6\% \\
  GLM-5.2-FP8 (753B)      & 81.5\% & & & 34.0\% & 14.0\% & 33.1\% & 44.6\% & & & 52.5\% & 22.9\%     & \textbf{60.0\%} & \textbf{58.6\%} \\
  DS-V4-Flash-0731 (304B) & 43.5\% & & & 22.1\% & 18.5\% & 28.1\% & \best{65.1} & & & \best{65.0} & 34.3\% & 51.4\% & 57.9\% \\
  Gemma-4-31B              & 77.7\% & & & 24.8\% & 17.7\% & 33.1\% & 63.4\% & & & 17.5\% & 14.3\% & 22.9\% & 31.8\% \\
  Qwen3.6-27B              & 56.7\% & & & 19.4\% & 15.1\% & 22.4\% & 58.9\% & & & 32.5\% & 17.1\% & 20.0\% & 46.8\% \\
  Qwen3.5-9B               & \phantom{0}3.2\% & & & \phantom{0}3.0\% & \phantom{0}1.9\% & \phantom{0}4.8\% & 22.9\% & & & \phantom{0}5.0\% & \phantom{0}0.0\% & \phantom{0}5.7\% & 18.6\% \\
  \midrule
  IndustrialCoder (32B)   & 32.6\% & & & 16.7\% & \phantom{0}9.1\% & 11.9\% & 24.6\% & & & 20.0\% & 11.4\% & 40.0\% & 26.4\% \\
  VeriCoder-14B            & 18.3\% & & & \phantom{0}6.9\% & \phantom{0}0.0\% & \phantom{0}0.0\% & 17.7\% & & & \phantom{0}0.0\% & \phantom{0}0.0\% & \phantom{0}2.9\% & \phantom{0}0.7\% \\
  ChipSeek-R1 (8B)         & 43.7\% & & & 11.6\% & \phantom{0}1.1\% & \phantom{0}6.9\% & \phantom{0}9.1\% & & & \phantom{0}0.0\% & \phantom{0}0.0\% & \phantom{0}0.0\% & \phantom{0}0.0\% \\
  CodeV-R1-RL-7B           & 21.4\% & & & \phantom{0}2.4\% & \phantom{0}0.0\% & \phantom{0}0.0\% & 10.9\% & & & \phantom{0}0.0\% &  \phantom{0}0.0\% &  \phantom{0}0.0\% &  \phantom{0}0.0\% \\
  LLM4Cov-Qwen3-4B             & 77.4\% & & & 22.4\% & \phantom{0}0.8\% & \phantom{0}0.0\% & \phantom{0}7.4\% & & & \phantom{0}2.5\% & \phantom{0}0.0\% & \phantom{0}0.0\% & \phantom{0}0.0\% \\
  \midrule
   \rowcolor{ourrow} CheckmateRTL-9B & 79.5\% & \cellcolor{ourrow} & \cellcolor{ourrow} & 29.5\% & 23.0\% & 15.8\% & 29.1\% & \cellcolor{ourrow} & \cellcolor{ourrow} & 25.0\% & 11.4\% & 20.0\% & 24.6\% \\
  \rowcolor{ourrow} CheckmateRTL-27B & \best{84.7} & \cellcolor{ourrow} & \cellcolor{ourrow} & \best{37.0} & \best{36.2} & \best{42.4} & 60.6\% & \cellcolor{ourrow} & \cellcolor{ourrow} & \best{65.0} & \best{42.9} & 31.4\% & 46.4\% \\
  \bottomrule
\end{tabular}%
}
\end{threeparttable}
\begin{minipage}{\linewidth}
\vspace{3pt}
\textdagger \, Scoring converted from commercial tools (Xcelium, IMC) to non-commercial (Verilator): Section ~\ref{sec:evaluation}. \;
* Upper-bound estimate, missing assertion coverage.
\end{minipage}
\end{table*}

\subsection{Evaluation Methodology and Setup} \label{sec:evaluation}

Our evaluation centers around CVDP~\cite{pinckney2025comprehensive} v1.1.0 design-verification tasks on two independent evaluation settings: non-agentic and heavy agentic. The former relies on self-contained single-turn prompts, whereas the latter deploys the model in a sandboxed real-world RTL environment using a coding-agent harness, for which we use OpenCode~\cite{opencode2026} adapted from CVDP authors' Claude Code scaffolding. Each problem spawns a new session, allowing the model to perform multiple tool-calls within its workspace before giving the final answer. Contrary to prior work~\cite{yu2026agentic} the scoring infrastructure is always kept hidden and we do not apply custom feedback in an outer iterative loop. We additionally report results for testbench stimulus on AutoEval-ECov~\cite{zhang2026llmcov}. 

For consistency, we evaluate every reported model ourselves using vLLM~\cite{kwon2023efficient}, with per-model recommended sampling parameters, unless explicitly stated otherwise. Because all benchmarks we present, except CVDP cid016, rely on commercial tooling, we port the scoring infrastructure to the open-source Verilator simulator~\cite{Snyder_Verilator}. All CVDP prompts are simulator-agnostic. We report Pass@1~\cite{chen2021evaluating} estimated from five samples.

\textbf{Testbench Stimulus Generation (cid012):} Given a specification and a test plan, the model must generate a stimulus-only testbench reaching a pre-defined code coverage target. The original flow uses the \textit{Average} column reported by IMC, whose aggregation between coverage types is not publicly documented. Instead, we opt for a flat sum over all coverage points exercised, as reported by Verilator. We retain the original coverage thresholds because CVDP golden testbench solutions are not publicly available for recalibration. CVDP cid012 comprises 67 non-agentic and 8 Heavy Agentic problems.

\textbf{Testbench Checking Generation (cid013):} Given a partial stimulus-only testbench, the model must add functional checking following a set of natural-language requirements. To be counted as correct, it must simulate successfully on the golden DUT and fail on all hidden bug-injected variants. We keep the same scoring, replacing Xcelium with Verilator~\cite{Snyder_Verilator}. It comprises 53 non-agentic and 7 Heavy Agentic problems.

\textbf{Assertion Generation (cid014):} Given a DUT and a set of requirements, the model must add SystemVerilog assertions in the RTL design, evaluated under predefined stimulus. The original evaluation flow requires all assertions to be satisfied, with 100\% assertion coverage. As of the time of writing, Verilator does not fully support assertion coverage. Our port thus gives an upper-bound estimate, checking only that assertions are present and satisfied. CVDP cid014 comprises 67 non-agentic and 7 Heavy Agentic problems.

\textbf{RTL Debugging and Bug Fixing (cid016):} Given an RTL codebase containing a bug causing incorrect output, along with an optional testbench, the model must diagnose and fix the bug. We keep its original OSS flow. CVDP cid016 comprises 35 non-agentic and 56 Heavy Agentic problems. 

\textbf{AutoEval-ECov~\cite{zhang2026llmcov}:} Reformulates 156 problems from VerilogEval~\cite{pinckney2025revisiting} as a testbench stimulus-generation benchmark. The model recieves specification and DUT and must generate a testbench reaching 100\% target code coverage. Authors additionally introduce CVDP-ECov, a variant of CVDP cid012 which appends the complete RTL files into the prompt.
 
Due to the tooling divergence, we acknowledge our scores as not directly comparable with those reported using the commercial flow. Among the limitations mentioned, cid014 is the weakest task in parity, reporting an upper-bound estimate. However, by evaluating every model under the same OSS flow, we ensure a uniform comparison and hope to significantly lower the barrier for future research on design verification.

\section{Results}

% --- General overview

Table~\ref{table:design-verification} compares our models against general open-weights models and RTL--specialized models. Our 27B model achieves the best, or tied-best, score across six of nine design verification tasks: AutoEval-ECov; CVDP non-agentic stimulus, checking, and assertion generation; and CVDP Heavy Agentic stimulus and checking. Improvements are stronger on stimulus and checking, directly targeted by our post-training recipe.

% --- Stimulus
On stimulus generation, our 27B model reaches 84.7\% on AutoEval-ECov~\cite{zhang2026llmcov} and 37.0\% on CVDP cid012, exceeding GLM-5.2-FP8~\cite{zeng2026glm}, the strongest baseline on both tasks. Our 9B model remains competitive, with 79.5\% and 29.5\%, respectively. Importantly, both models outperform their respective base models and Gemma-4-31B~\cite{team2026gemma}, the teacher we distill from, going beyond teacher imitation. Among RTL--specialized models, LLM4Cov~\cite{zhang2026llmcov} achieves 77.4\% on AutoEval-ECov and 22.4\% on CVDP cid012. Under its CVDP-ECov~\cite{zhang2026llmcov} reformulation of cid012, using their specialized prompt and appending the RTL repo as context into the prompt, LLM4Cov improves to 32.2\%. Still, remaining below our 37.0\% obtained without any specific prompt nor additional RTL context.

% --- Checking
The largest non-agentic improvement appears in functional checking. Our 27B model obtains 36.2\% on cid013, exceeding the next strongest baseline, Kimi-K2.5~\cite{team2026kimi}, by 12.8 percentage points. Our 9B model reaches 23.0\%, within 0.4 percentage points of Kimi-K2.5 and above all RTL--specialized baselines. IndustrialCoder~\cite{yang2026incoder} achieves a mere 9.1\% while none of the other specialized models surpass 1.1\% due to the strictness of the evaluation where a testbench is considered correct if and only if it rejects every hidden variant while passing on the golden DUT. Table~\ref{table:checking-reward-ablation} quantifies the importance of the \textit{Checking} objective on our 9B model: removing checking rewards collapses checking pass@1 from 23.0\% to 0.4\%, while stimulus performance remains stable. These results highlight that stimulus coverage and functional checking are distinct capabilities with each requiring special attention.

For the remaining non-agentic CVDP tasks, our 27B model leads the non-agentic upper-bound estimate for assertion generation, cid014, but shows marginal gains on RTL debugging, cid016, over its base model. Unlike our training methodology, cid016 requires repairing an RTL implementation rather than generating a verification artifact, i.e. a testbench.
\begin{table}[t]
\centering
\caption{Model performance on non-agentic code-generation tasks.}
\setlength{\tabcolsep}{3pt}
\resizebox{0.75\columnwidth}{!}{%
\begin{tabular}{@{}l cc@{}}
  \toprule
  & \multicolumn{2}{c}{CVDP Spec$\leftrightarrow$RTL} \\
  \cmidrule{2-3}
  Model & cid003 & cid006 \\
  \midrule
  Kimi-K2.5        & \best{56.2} & 70.5\% \\
  Gemma-4-31B      & 48.2\% & 67.7\% \\
  Qwen3.6-27B      & 37.2\% & 68.3\% \\
  \midrule
  IndustrialCoder (32B)  & 28.5\% & 55.3\% \\
  ACE-RTL-Generator$\,^\ast$ (32B)       & 49.7\% & -- \\
  LLM4Cov-Qwen3-4B    & \phantom{0}1.5\% & 39.9\% \\
  \midrule
  \rowcolor{ourrow} CheckmateRTL-9B  & 29.2\% & 20.8\% \\
  \rowcolor{ourrow} CheckmateRTL-27B & 45.1\% & \best{71.3} \\
  \bottomrule
  \addlinespace[1pt]
  \multicolumn{3}{l}{\footnotesize $^\ast$External results from Deng et~al. \cite{deng2026ace}} \\
\end{tabular}%
}
\label{table:spec-to-rtl}
\end{table}

Table~\ref{table:spec-to-rtl} evaluates transfer beyond design verification tasks. Our 27B model reaches 45.1\% for specification-to-RTL code-generation task, cid003, within 4.6 percentage points of 32B ACE-RTL-Generator~\cite{deng2026ace}, a model specifically trained for such task, and leads code comprehension, cid006, with a mean BLEU score of 71.3. These results are directly comparable as both retain the original open-source evaluation flow.

% --- "Non-Agentic -> Heavy Agentic transition effect" + tool-calling

The learned verification capabilities also transfer to the Heavy Agentic setting. Despite training exclusively on single-turn with tool-calling disabled, our 27B model ties with frontier DeepSeek-V4-Flash-0731~\cite{deepseekai2026deepseekv4} for the highest stimulus score at 65.0\% and leads checking at 42.9\%. Relative to its base model, these represent improvements of 32.5 and 25.8 percentage points, respectively. The transfer remains task-specific though, assertion generation improves but remains further away from the best; while debugging remains effectively unchanged.

Especially, RTL--specialized baselines collapse to near-zero scores under Heavy Agentic, suggesting that RTL knowledge alone is not enough when models must use tools to operate over a codebase. This can be exemplified best via trace inspection on stimulus generation, cid012: although the task requires reaching a coverage target, all models quickly default to Icarus Verilog simulation which would be perfectly valid for debugging tasks, but said simulator lacks coverage support, resulting in a poor tool-choice despite Verilator being available in the environment and supporting coverage. DeepSeek-V4-Flash-0731 is the only evaluated model that consistently invokes Verilator to actively measure coverage, coincidentally, obtaining the highest average score across all evaluated Heavy Agentic tasks.

\section*{Conclusions}
% --- Wrap up
This work introduces CheckmateRTL, a post-training recipe for testbench stimulus-generation and functional checking. We demonstrate that both stimulus and checking can coexist within a RLVR training regime through three logically ordered objectives of increasing complexity: \textit{Syntax}, \textit{Stimulus} and \textit{Checking}. Actively discouraging from functionally empty ``no-op'' testbenches. To address the scaling cost of evaluating each candidate testbench against multiple faulty DUT variants, we programmatically generate netlist-level mutations, which we found out at a smaller scale to be mostly non-equivalent, allowing our methodology to scale through training. To the best of our knowledge, this is the first LLM post-training methodology for direct SystemVerilog testbench generation to explicitly target functional checking as a core model capability and the first to report substantial gains on non-agentic CVDP cid013, outperforming the strongest baseline by 12.8 percentage points.

\section*{Acknowledgment}
This work is supported by the AI4S fellowships awarded to Cristian Gutierrez-Gomez, Emanuele Parisi, Razine Moundir Ghorab and Gokcen Kestor as part of the ``Generaci\'on D'' initiative, Red.es, Ministerio para la Transformaci\'on Digital y de la Funci\'on P\'ublica, for talent attraction (C005/24-ED CV1), funded by the European Union NextGenerationEU funds, through PRTR. It is also partially supported by the ODE4EC-PIV project, co-funded by the European Union under grant agreement No.~101252356 and supported by the Chips Joint Undertaking and its members, including top-up funding by Portugal, Germany, Switzerland, Italy, Austria, Sweden, Spain and Denmark; by the ELLIOT project, funded by the European Union under grant agreement No.~101214398; and by the project PID2023-146511NB-I00, funded by the Spanish Ministry of Science, Innovation and Universities MCIU/AEI/10.13039/501100011033 and EU ERDF. In addition, it is carried out with the support of the Departament de Recerca i Universitats of the Generalitat de Catalunya, through the research group grants 2025 SGR 00874 (UPC CAP) and 2025 SGR 00740 (ACAP). We thank the developers of the open-source EDA tools this work builds on, Icarus Verilog, Verilator and Yosys, and the Si2 LLM Benchmarking Coalition for continued discussions and feedback. We are grateful to the Operations department at BSC for their technical support.
\newpage
\bibliographystyle{IEEEtran}
\bibliography{references}

\begin{thebibliography}{10}
\providecommand{\url}[1]{#1}
\csname url@samestyle\endcsname
\providecommand{\newblock}{\relax}
\providecommand{\bibinfo}[2]{#2}
\providecommand{\BIBentrySTDinterwordspacing}{\spaceskip=0pt\relax}
\providecommand{\BIBentryALTinterwordstretchfactor}{4}
\providecommand{\BIBentryALTinterwordspacing}{\spaceskip=\fontdimen2\font plus
\BIBentryALTinterwordstretchfactor\fontdimen3\font minus \fontdimen4\font\relax}
\providecommand{\BIBforeignlanguage}[2]{{%
\expandafter\ifx\csname l@#1\endcsname\relax
\typeout{** WARNING: IEEEtran.bst: No hyphenation pattern has been}%
\typeout{** loaded for the language `#1'. Using the pattern for}%
\typeout{** the default language instead.}%
\else
\language=\csname l@#1\endcsname
\fi
#2}}
\providecommand{\BIBdecl}{\relax}
\BIBdecl

\bibitem{siemens_wilson_2026_functional_verification}
{Siemens EDA} and {Wilson Research Group}, ``2026 {Siemens EDA} and {Wilson Research Group} functional verification study,'' Siemens Digital Industries Software, Industry Study, 2026.

\bibitem{wei2025vericoder}
A.~Wei, H.~Tan, T.~Suresh, D.~Mendoza, T.~S. F.~X. Teixeira, K.~Wang, C.~Trippel, and A.~Aiken, ``Veri{C}oder: Enhancing {LLM}-based {RTL} code generation through functional correctness validation,'' in \emph{NeurIPS 2025 Fourth Workshop on Deep Learning for Code}, 2025.

\bibitem{wang2025insights}
N.~Wang, B.~Yao, J.~Zhou, Y.~Hu, X.~Wang, Z.~Jiang, and N.~Guan, ``Insights from verification: Training a {V}erilog generation {LLM} using reinforcement learning with testbench feedback,'' in \emph{Proceedings of the 63rd ACM/IEEE Design Automation Conference}, ser. DAC '26, 2026.

\bibitem{zhu2026qimeng}
Y.~Zhu, D.~Huang, H.~Lyu, X.~Zhang, C.~Li, W.~Shi \emph{et~al.}, ``Qi{M}eng-{C}ode{V}-{R}1: Reasoning-enhanced {V}erilog generation,'' \emph{Advances in Neural Information Processing Systems}, vol.~38, pp. 154\,266--154\,300, 2026.

\bibitem{chen2026chipseek}
Z.~Chen, K.~Chang, Z.~Li, C.~Li, X.~He, C.~Chen \emph{et~al.}, ``Chip{S}eek: Optimizing {V}erilog generation via {EDA}-integrated reinforcement learning,'' in \emph{Proceedings of the 64th Annual Meeting of the Association for Computational Linguistics (Volume 1: Long Papers)}, 2026.

\bibitem{deng2026ace}
C.~Deng, Z.~Yu, G.-T. Liu, N.~Pinckney, B.~Khailany, and H.~Ren, ``{ACE-RTL}: When agentic context evolution meets {RTL}-specialized {LLM}s,'' \emph{NSF Workshop on Agents for Chip Design Automation}, 2026.

\bibitem{zhang2025llm4dv}
Z.~Zhang, B.~Szekely, P.~Gimenes, G.~Chadwick, H.~McNally, J.~Cheng \emph{et~al.}, ``{LLM4DV}: Using large language models for hardware test stimuli generation,'' in \emph{2025 IEEE 33rd Annual International Symposium on Field-Programmable Custom Computing Machines (FCCM)}, 2025.

\bibitem{zhang2026llmcov}
H.~Zhang, Z.~Yu, C.-T. Ho, H.~Ren, B.~Khailany, and J.~Zhao, ``{LLM4Cov}: Execution-aware agentic learning for high-coverage testbench generation,'' in \emph{Forty-third International Conference on Machine Learning}, 2026.

\bibitem{nadimi2025tb}
B.~Nadimi, K.~Filom, D.~Chen, and H.~Zheng, ``{TB} or not {TB}: Coverage-driven direct preference optimization for {V}erilog stimulus generation,'' \emph{arXiv preprint arXiv:2511.15767}, 2025.

\bibitem{zhang2026chorus}
H.~Zhang, S.~Lu, Z.~Yu, C.-T. Ho, B.~Khailany, and J.~Zhao, ``{CHORUS}: Complementary experts for high-coverage testbench stimulus generation,'' \emph{arXiv preprint arXiv:2608.10090}, 2026.

\bibitem{kochar2026grpo}
D.~V. Kochar, N.~Pinckney, G.-T. Liu, C.-T. Ho, C.~Deng, H.~Ren, and B.~Khailany, ``{GRPO} with {S}tate {M}utations: Improving {LLM}-based hardware test plan generation,'' in \emph{2026 27th International Symposium on Quality Electronic Design (ISQED)}.\hskip 1em plus 0.5em minus 0.4em\relax IEEE, 2026, pp. 1--8.

\bibitem{jasper2025buggen}
S.~Jasper, M.~Luu, E.~Pan, A.~Tyagi, M.~Quinn, J.~Hu, and D.~Houngninou, ``Bug{G}en: A self-correcting multi-agent {LLM} pipeline for realistic {RTL} bug synthesis,'' in \emph{2025 ACM/IEEE 7th Symposium on Machine Learning for CAD (MLCAD)}, 2025, pp. 1--9.

\bibitem{Yosys}
C.~Wolf, ``Yosys {O}pen {SY}nthesis {S}uite,'' \url{https://yosyshq.net/yosys/}.

\bibitem{thakur2024verigen}
S.~Thakur, B.~Ahmad, H.~Pearce, B.~Tan, B.~Dolan-Gavitt, R.~Karri, and S.~Garg, ``Veri{G}en: A large language model for {V}erilog code generation,'' \emph{ACM Transactions on Design Automation of Electronic Systems}, 2024.

\bibitem{lu2024rtllm}
Y.~Lu, S.~Liu, Q.~Zhang, and Z.~Xie, ``{RTLLM}: An open-source benchmark for design {RTL} generation with large language model,'' in \emph{2024 29th Asia and South Pacific Design Automation Conference (ASP-DAC)}, 2024.

\bibitem{pinckney2025revisiting}
N.~Pinckney, C.~Batten, M.~Liu, H.~Ren, and B.~Khailany, ``Revisiting {V}erilog{E}val: A year of improvements in large-language models for hardware code generation,'' \emph{ACM Transactions on Design Automation of Electronic Systems}, vol.~30, no.~6, pp. 1--20, 2025.

\bibitem{10.1145/3670474.3685948}
C.~Batten, N.~Pinckney, M.~Liu, H.~Ren, and B.~Khailany, ``Py{HDL}-{E}val: An {LLM} evaluation framework for hardware design using {P}ython-embedded {DSL}s,'' in \emph{Proceedings of the 2024 ACM/IEEE International Symposium on Machine Learning for CAD}, ser. MLCAD '24, 2024.

\bibitem{abdelatty2025pluto}
M.~Abdelatty, M.~Nouh, J.~Rosenstein, and S.~Reda, ``Pluto: A benchmark for evaluating efficiency of {LLM}-generated hardware code,'' in \emph{2026 IEEE International Conference on LLM-Aided Design (ICLAD)}, 2026.

\bibitem{garcia2025turtle}
D.~Garcia-Gasulla, G.~Kestor, E.~Parisi, M.~Albert{\'\i}-Binimelis, C.~Gutierrez, R.~M. Ghorab, O.~Montenegro, B.~Homs, and M.~Moreto, ``Tu{RTL}e: A unified evaluation of {LLM}s for {RTL} generation,'' in \emph{2025 ACM/IEEE 7th Symposium on Machine Learning for CAD (MLCAD)}, 2025.

\bibitem{albertibinimelis2026revisiting}
M.~Alberti-Binimelis, C.~Gutierrez-Gomez, D.~Garcia-Gasulla, E.~Parisi, R.~Moundir~Ghorab, O.~Montenegro, B.~Homs, M.~Moreto, and G.~Kestor, ``Revisiting {TuRTLe}: A comprehensive evaluation of {LLMs} for {RTL} generation,'' \emph{ACM Transactions on Design Automation of Electronic Systems}, Jul. 2026.

\bibitem{pinckney2025comprehensive}
N.~Pinckney, C.~Deng, C.-T. Ho, Y.-D. Tsai, M.~Liu, W.~Zhou, B.~Khailany, and H.~Ren, ``Comprehensive {V}erilog {D}esign {P}roblems: A next-generation benchmark dataset for evaluating large language models and agents on {RTL} design and verification,'' \emph{arXiv preprint arXiv:2506.14074}, 2025.

\bibitem{jimenez2023swebench}
C.~E. Jimenez, J.~Yang, A.~Wettig, S.~Yao, K.~Pei, O.~Press, and K.~Narasimhan, ``{SWE-bench}: Can language models resolve real-world {GitHub} issues?'' in \emph{International Conference on Learning Representations}, 2024.

\bibitem{yubeaton2026verithoughts}
P.~Yubeaton, A.~Nakkab, W.~Xiao, L.~Collini, R.~Karri, C.~Hegde, and S.~Garg, ``Veri{T}houghts: Enabling automated {V}erilog code generation using reasoning and formal verification,'' \emph{Advances in Neural Information Processing Systems}, vol.~38, 2026.

\bibitem{guo2025deepseek}
D.~Guo, D.~Yang, H.~Zhang, J.~Song, P.~Wang, Q.~Zhu \emph{et~al.}, ``Deep{S}eek-{R}1 incentivizes reasoning in {LLM}s through reinforcement learning,'' \emph{Nature}, vol. 645, no. 8081, pp. 633--638, Sep 2025.

\bibitem{teknium2025hermes}
R.~Teknium, R.~Jin, J.~Suphavadeeprasit, D.~Mahan, J.~Quesnelle, J.~Li, C.~Guang, S.~Sands, and K.~Malhotra, ``Hermes 4 technical report,'' \emph{arXiv preprint arXiv:2508.18255}, 2025.

\bibitem{ho2025verilogcoder}
C.-T. Ho, H.~Ren, and B.~Khailany, ``Verilog{C}oder: Autonomous {V}erilog coding agents with graph-based planning and abstract syntax tree ({AST})-based waveform tracing tool,'' in \emph{Proceedings of the AAAI Conference on Artificial Intelligence}, vol.~39, no.~1, 2025, pp. 300--307.

\bibitem{yu2026agentic}
C.~Yu, C.~Deng, N.~Pinckney, and B.~Khailany, ``Agentic hardware design as repository-level code evolution,'' \emph{arXiv preprint arXiv:2606.28279}, 2026.

\bibitem{agentrys2026cvdp}
\BIBentryALTinterwordspacing
Y.-D. Tsai, D.~Ding, W.~Li, and H.~Ren, ``Agentrys: Self-improving agent solving {CVDP} {RTL} coding tasks,'' February 2026. [Online]. Available: \url{https://agentrys.ai/case-studies/cvdp-rtl-coding}
\BIBentrySTDinterwordspacing

\bibitem{yubeaton2026exploring}
P.~Yubeaton, S.~Garg, and C.~Hegde, ``Exploring the agentic frontier of {V}erilog code generation,'' \emph{arXiv preprint arXiv:2603.19347}, 2026.

\bibitem{opencode2026}
\BIBentryALTinterwordspacing
{Anomaly}, ``{OpenCode}: The open source coding agent,'' 2026. [Online]. Available: \url{https://github.com/anomalyco/opencode}
\BIBentrySTDinterwordspacing

\bibitem{kocetkov2023the}
D.~Kocetkov, R.~Li, L.~B. Allal, J.~Li, C.~Mou, Y.~Jernite \emph{et~al.}, ``The stack: 3 {TB} of permissively licensed source code,'' \emph{Transactions on Machine Learning Research}, 2023.

\bibitem{abdelatty2025metrex}
M.~Abdelatty, J.~Ma, and S.~Reda, ``Met{R}ex: A benchmark for {V}erilog code metric reasoning using {LLM}s,'' in \emph{Proceedings of the 30th Asia and South Pacific Design Automation Conference}, 2025, pp. 995--1001.

\bibitem{williams2002icarus}
S.~Williams and M.~Baxter, ``Icarus {V}erilog: open-source {V}erilog more than a year later,'' \emph{Linux Journal}, vol. 2002, no.~99, p.~3, 2002.

\bibitem{team2026gemma}
{Gemma Team}, S.~E. Abd, V.~Aggarwal, R.~Algayres, A.~Andreev, O.~Bachem, I.~Ballantyne \emph{et~al.}, ``Gemma 4 technical report,'' \emph{arXiv preprint arXiv:2607.02770}, 2026.

\bibitem{kwon2023efficient}
W.~Kwon, Z.~Li, S.~Zhuang, Y.~Sheng, L.~Zheng, C.~H. Yu \emph{et~al.}, ``Efficient memory management for large language model serving with {P}aged{A}ttention,'' in \emph{Proceedings of the ACM SIGOPS 29th Symposium on Operating Systems Principles}, 2023.

\bibitem{yang2025qwen3}
A.~Yang, A.~Li, B.~Yang, B.~Zhang, B.~Hui, B.~Zheng \emph{et~al.}, ``Qwen3 technical report,'' \emph{arXiv preprint arXiv:2505.09388}, 2025.

\bibitem{yu2026dapo}
Q.~Yu, Z.~Zhang, R.~Zhu, Y.~Yuan, X.~Zuo, Y.~Yue \emph{et~al.}, ``{DAPO}: An open-source {LLM} reinforcement learning system at scale,'' \emph{Advances in Neural Information Processing Systems}, vol.~38, 2026.

\bibitem{von_Werra_TRL_Transformers_Reinforcement_2020}
\BIBentryALTinterwordspacing
L.~von Werra, Y.~Belkada, L.~Tunstall, E.~Beeching, T.~Thrush, N.~Lambert \emph{et~al.}, ``{TRL: Transformers Reinforcement Learning},'' Mar. 2020. [Online]. Available: \url{https://github.com/huggingface/trl}
\BIBentrySTDinterwordspacing

\bibitem{lambert2024tulu}
N.~Lambert, J.~Morrison, V.~Pyatkin, S.~Huang, H.~Ivison, F.~Brahman \emph{et~al.}, ``Tulu 3: Pushing frontiers in open language model post-training,'' in \emph{Second Conference on Language Modeling}, 2025.

\bibitem{Snyder_Verilator}
\BIBentryALTinterwordspacing
W.~Snyder, P.~Wasson, D.~Galbi, G.~Lore \emph{et~al.}, ``{Verilator}.'' [Online]. Available: \url{https://github.com/verilator/verilator}
\BIBentrySTDinterwordspacing

\bibitem{chen2021evaluating}
M.~Chen, J.~Tworek, H.~Jun, Q.~Yuan, H.~P. D.~O. Pinto, J.~Kaplan \emph{et~al.}, ``Evaluating large language models trained on code,'' \emph{arXiv preprint arXiv:2107.03374}, 2021.

\bibitem{zeng2026glm}
A.~Zeng, X.~Lv, Z.~Hou, Z.~Du, Q.~Zheng, B.~Chen \emph{et~al.}, ``{GLM}-5: from vibe coding to agentic engineering,'' \emph{arXiv preprint arXiv:2602.15763}, 2026.

\bibitem{team2026kimi}
{Kimi Team}, T.~Bai, Y.~Bai, Y.~Bao, S.~Cai, Y.~Cao, Z.~Chai \emph{et~al.}, ``{Kimi K2.5}: Visual agentic intelligence,'' \emph{arXiv preprint arXiv:2602.02276}, 2026.

\bibitem{yang2026incoder}
J.~Yang, W.~Zhang, J.~Wu, J.~Cheng, T.~Zheng, F.~Xu \emph{et~al.}, ``{I}n{C}oder-32{B}-{T}hinking: Industrial code world model for thinking,'' in \emph{Proceedings of the 2026 Conference on Empirical Methods in Natural Language Processing}, Oct. 2026, pp. 41\,611--41\,628.

\bibitem{deepseekai2026deepseekv4}
A.~Xu, B.~Lin, B.~Xue, B.~Wang, B.~Xu, B.~Wu \emph{et~al.}, ``Deep{S}eek-{V}4: Towards highly efficient million-token context intelligence,'' \emph{arXiv preprint arXiv:2606.19348}, 2026.

\end{thebibliography}

\end{document}